\documentclass[
 pra,
 amsmath,amssymb,
 aps, superscriptaddress,
]{revtex4-2}

\usepackage{graphicx}
\usepackage{dcolumn}
\usepackage{bm}
\usepackage{hyperref}
\usepackage{setspace}
\usepackage{xcolor}
\usepackage{soul}

\DeclareRobustCommand{\equalmark}{%
  \texorpdfstring{%
    \hyperlink{equal-contribution}{\textsuperscript{\textparagraph}}%
  }{}%
}

\makeatletter
\newcommand{\equalcontributionnote}{%
  \begingroup
    \def\@thefnmark{\textparagraph}%
    \H@@footnotetext{%
      \hypertarget{equal-contribution}{}%
      These authors contributed equally to this work.%
    }%
  \endgroup
}
\makeatother

\begin{document}

\title{Tunneling properties of ultracold atoms in holographic \texorpdfstring{$Y$}{Y}-junctions}

\author{Nikita Titov\equalmark}
\email{nikita.titov@units.it}
\affiliation{Department of Physics, University of Trieste, Strada Costiera 11, 34151 Trieste, Italy}

\author{Renzo Testa\equalmark}
\email{rt202@st-andrews.ac.uk}
\affiliation{SUPA School of Physics \& Astronomy, University of St Andrews, North Haugh, St Andrews KY16 9SS, UK}
 
\author{Donatella Cassettari}
\email{dc43@st-andrews.ac.uk}
\affiliation{SUPA School of Physics \& Astronomy, University of St Andrews, North Haugh, St Andrews KY16 9SS, UK}

\author{Andrea Trombettoni}
\email{atrombettoni@units.it}
\affiliation{Department of Physics, University of Trieste, Strada Costiera 11, 34151 Trieste, Italy}
\affiliation{INFN, Sezione di Trieste, Via Bonomea 265, I-34136 Trieste, Italy}

\date{\today}

\begin{abstract}
Ultracold atoms in 
tunable potentials provide a versatile platform for 
controlling quantum dynamics in a variety of geometries and configurations. Among them, junctions of three (or more) waveguides merging in a central region, forming a Y-shaped structure, constitute fundamental building blocks. They can be used to enable the splitting and recombination of matter waves and to create more complicated circuits. Here, we study the tunneling across the center of two different $Y$-junction geometries: a discrete geometry consisting of three lattice chains, and a continuous geometry consisting of three continuous waveguides. Our goal is to explore whether the tunneling time is short enough to allow for the proposal and realization of experiments, and 
to elucidate how the details of the 
merging in the central region determine the tunneling coefficients. Using analytical and variational methods, we estimate the tunneling rate in the weakly interacting regime for realistic parameters in both systems. Additionally, we generate experimentally the corresponding holographic light intensity profiles with a spatial light modulator, and we determine the corresponding tunneling rates. The results are discussed and future perspectives are outlined.
\end{abstract}

\maketitle
\equalcontributionnote

\tableofcontents

\section{Introduction}

Quantum gases confined in highly tunable optical and magnetic potentials have emerged as a successful platform for the exploration of many-body quantum dynamics \cite{bloch2008many,lewenstein2012ultracold,gross2017quantum}. Among the many advancements, the use of optical lattices has proved to be an important tool for tuning trapping potentials
\cite{cataliotti2001josephson,greiner2002quantum,albiez2005direct,anker2005nonlinear,morsch2006dynamics,levin2012ultracold,schafer2020tools,chanda2025recent}. The development of optical trapping techniques based on
optical tweezers \cite{browaeys2020many,kaufman2021quantum},
digital micromirror devices (DMD) \cite{gauthier2021dynamic},
and spatial light modulators (SLM)
\cite{bruce2015feedback,gauthier2021dynamic}
has further extended these capabilities, enabling the
realization of highly configurable optical potentials
with arbitrary geometries.

The remarkable level of control over the geometry of the potential and over the ultracold system, including the use of possibly more species or hyperfine levels of bosons, fermions and mixtures and the control over their interparticle interactions \cite{pethick2008bose,pitaevskii2016bose}, has allowed substantial progress ranging from the implementation of quantum simulations \cite{bloch2008many,halimeh2025cold,wang2026ultracold} to the study and characterization of quantum dynamics in different paradigmatic geometries such as ultracold Josephson junctions \cite{albiez2005direct,levy2007the,leblanc2011dynamics,betz2011two,valtolina2015josephson,spagnolli2017crossing,luick2020ideal,biagioni2024measurement,mukhopadhyay2024observation}, one-dimensional waveguides, \cite{paredes2004tonks,stoferle2004transition,kinoshita2004observation,moritz2005confinement,kinoshita2006quantum,haller2010pinning,liao2010spin,cazalilla2011one,pagano2014a,bouchoule2022generalized,shah2023probing,le2023observation,guo2024observation} and ring traps \cite{gupta2005bose,ramanathan2011superflow,eckel2014hysteresis,bell2016bose,pandey2019hypersonic,guo2020supersonic,degoerdeherve2021a,cai2022persistent,pezze2024stabilizing,xhani2026tuning}. These paradigmatic geometries constitute fundamental elements for the realization of more complex structures, such as atomic circuits, whose investigation is active in several research areas such as atomtronics \cite{amico2021roadmap} and quantum transport \cite{shan2023introduction,polo2025persistent}. In ultracold circuits, atomic matter waves play the role of electrons in traditional electronic circuits, and the confining potentials are the analogue of wires and other circuit elements \cite{seaman2007atomtronics,ruy2012experimental}. These platforms provide a natural playground to investigate phenomena such as matter wave interferometry and quantum many-body physics \cite{cronin2009optics,aghamalyan2015coherent,chien2015quantum}. 

A fundamental building block of many types of circuits is the junction, splitting an incoming matter wave or recombining it from several inputs. The simplest junction is given by three waveguides connected in a central point or region through which they are coupled, such that an exchange of particles occurs. This geometry, often referred to as $Y$-junction, is tractable by analytical and numerical methods, and furthermore, it may show effects of a localized defect (the central region) and increased connectivity in the center \cite{oshikawa2006junctions,tokuno2008dynamics,haug2019andreev,giuliano2019real}. Experimentally, implementations of $Y$-junctions and crossed waveguides remain relatively scarce. Their use as a beam splitter for cold atoms have been investigated in \cite{cassettari2000beam,muller2000waveguide,ryu2015integrated,gauthier2016direct}. However, in these cases, no potential barrier was present in the central region, hence the tunneling regime could not be accessed. 
The current advancements in optical tweezers and in general holographic techniques, based on DMDs and SLMs, makes it realistically feasible to generate $Y$-potentials with a tunable energy barrier in the central region, with a spatial extent such that the tunneling times are compatible with the experimental lifetimes. 
As we argue in this paper, this spatial extent cannot be much larger than a few microns.

One can also consider the discretized version of the $Y$-junction, where three (or more) chains of discrete sites, instead of smooth waveguides, are connected at their end points. This geometry can be realized either by superimposing an optical lattice onto the waveguides, or by directly producing potential wells at the positions of the sites using holographic techniques. The $Y$-junction with discrete sites has been studied in the context of Bose-Einstein condensation \cite{burioni2001bose,brunelli2004topology}, and in the context of classical and quantum spin models \cite{guo2006density,kumar2016efficient,titov2026laplacian,titov2026on}, where the importance of a ground state localized around the center has been discussed. Furthermore, for quantum spin models such as the $XX$ model (i.e., hard-core bosons), it has been established that this graph structure leads to the appearance of the Kondo effect arising from the center acting as an effective impurity, and therefore screening the spins around it \cite{crampe2013quantum,tsvelik2013majorana,buccheri2015thermodynamics,giuliano2016two,buccheri2016holographic}. The same effect takes place for strongly interacting bosons on the $Y$-graph or junction, and its experimental feasibility has been studied in \cite{buccheri2016holographic}.

When the junction operates in the weak-link regime \cite{barone1982physics}, the particle transfer between the connected regions is governed by a tunneling Hamiltonian. As such, it is important to determine the tunneling characteristics of the junction at hand. In case of a BEC in a double well or a periodic potential, this can be done by deriving an effective Bose-Hubbard model \cite{jaksch1998cold}, whose interaction and hopping parameters are determined by overlap and local integrals of Wannier functions localized in one site \cite{jaksch1998cold,trombettoni2001discrete,smerzi2003nonlinear,ananikian2006gross}. More generally, the tunneling dynamics between two or more coupled spatial regions can be described using closely-related effective approaches \cite{meier2001josephson,piazza2010current,singh2020josephson,saha2021dynamical}. In weakly-coupled condensate systems, the tunneling coupling directly sets the characteristic scale of Josephson transport, making its quantitative determination essential to relate a given trapping geometry to the resulting dynamics \cite{smerzi1997quantum,raghavan1999coherent,albiez2005direct}. In this way, as long as the validity of this approximation is fulfilled, one can reduce the tunneling physics to a single or a few parameters which, once determined, govern the dynamics. 

Hence, motivated by the determination of tunneling coefficients in a realistic setup, in the following we consider the tunneling Hamiltonian in $Y$-junctions achievable with an SLM. The increasingly sophisticated potential landscapes for ultracold atoms \cite{nogrette2014single,kaufman2018microscopic,smith2021generation} provide a flexible route for generating arbitrary trapping geometries with high precision \cite{gaunt2012robust,harte2014conjugate,gauthier2016direct}, making them an attractive platform for realizing circuits beyond simple ring or lattice configurations. Despite these advances, experimental realizations of junction geometries with well-characterized transport properties remain comparatively limited, and a detailed understanding of the tunneling properties in such structures is still needed.

The aim of this paper is twofold: first, we determine the tunneling rates for two realizations of the $Y$-junction, one with discrete sites along the legs and the other with smooth waveguides, finding the dimensions of the potential necessary to observe tunneling at a realistic rate. Second, we use an SLM to experimentally generate and characterize the corresponding optical intensity profiles, demonstrating the feasibility of these $Y$-junctions with off-the-shelf optical components.

\section{Potential profiles}\label{sec:2}
As described in the Introduction, we study two types of junctions for which we will determine the tunneling properties in the following sections. In both cases, we consider a confining trap in the $z$ direction such that the junction lies in the $x$-$y$ plane. The total potential $V_{\mathrm{tot}}$ can be written as:
\begin{equation}
    V_{\mathrm{tot}}(x,y,z)=V_{i}(x,y)+\frac{1}{2}m\omega_z^2 z^2,\quad i=1,2\label{eq:Vtot}
\end{equation}
where $m$ is the mass of a single particle. The potentials in the $x$-$y$ plane $V_i$ will be defined in the following and refer to the discrete realization (i=1) and the continuous one (i=2). We assume that in the $z$-direction the confinement is such that the dynamics is frozen. In typical experimental setups $\omega_{z} \sim  2\pi \times (10-1000)\,\mathrm{Hz}$.

In general, optical potentials can be designed with blue-detuned light or with red-detuned light with respect to a given resonance line, resulting in repulsive or attractive potentials, respectively \cite{grimm2000optical}. In this paper, we present both cases: blue-detuned junctions are presented in this section, while red-detuned junctions are presented in Appendix \ref{app:1}. However, all experimental intensity profiles (see experimental methods in Appendix \ref{app:0}) were obtained using light at $1064\,\mathrm{nm}$, which is red-detuned with respect to resonance lines. Therefore, for the purpose of estimating tunneling rates, we assume that, in an experiment with atoms, the junctions in this section would be implemented using blue-detuned light at $532\,\mathrm{nm}$. Since the SLM is a diffractive optical element, and the diffraction limit scales linearly with wavelength, the dimensions of the resulting intensity profiles at $532\,\mathrm{nm}$ would be reduced by a factor of two compared with those measured at $1064\,\mathrm{nm}$. This reduction in size is advantageous, as it leads to increased tunneling rates.

\subsection{Discrete \texorpdfstring{$Y$}{Y}-junction}

The first geometry consists of Gaussian potential wells arranged in three chains meeting at a central triangular junction (see Fig.~\ref{fig:junctions}(a)). We refer to this geometry as the discrete $Y$-junction. Each chain contains $N_s$ sites, labeled by $j=0,\ldots,N_s-1$, and is identified by the index $\alpha=1,2,3$. The three sites with $j=0$ form an equilateral triangle centered at the origin.

For chains separated by an angle of $2\pi/3$, we introduce the unit direction vectors
\begin{equation}
\mathbf e_\alpha=(\cos\theta_\alpha,\sin\theta_\alpha),
\qquad
\theta_\alpha=\frac{2\pi\alpha}{3}+\frac{\pi}{2}.
\label{eq:basisvec}
\end{equation}
Let $d$ denote the side length of the central triangle and $d_{\mathrm{bulk}}$ the spacing between neighboring sites within each chain. These two distances can be chosen independently. The site positions are then
\begin{equation}
\mathbf R_{j,\alpha}
=
\left(\frac{d}{\sqrt{3}}+j d_{\mathrm{bulk}}\right)
\mathbf e_\alpha.
\label{eq:sitepositions}
\end{equation}

The potential in the $x$-$y$ plane is modeled as
\begin{equation}
V_{\mathrm{wells}}(\mathbf r)
=
-\sum_{\alpha=1}^{3}\sum_{j=0}^{N_s-1}
V_w
\exp\left[
-\frac{|\mathbf r-\mathbf R_{j,\alpha}|^2}{2\sigma^2}
\right],
\qquad \mathbf r=(x,y),
\label{eq:Vwells}
\end{equation}
where $V_w>0$ is the depth of each individual Gaussian contribution and $\sigma$ is its spatial standard deviation. For an isolated well, the harmonic trapping frequency is
\begin{equation}
\omega^{(0)}
=
\sqrt{\frac{V_w}{m\sigma^2}},
\end{equation}
where $m$ is the atomic mass. The local trapping frequencies of the full potential can differ from this expression because neighboring Gaussian wells also contribute to its curvature. Since this potential should be generated by a blue-detuned laser, the center of the wells correspond to minima of the light intensity field. To account for the finite extent of the experimental light field, we restrict the illuminated background to a Y-shaped region of width $w$ and length $L$, described by the set $\Omega_{w,L}$ defined below in \eqref{eq:Omega}. The total potential is then given by:
\begin{equation}
    V_{1}(\mathbf r)=\mathbf 1_{\Omega_{w,L}}\left\{V_w-\sum_{\alpha=1}^{3}\sum_{j=0}^{N_s-1}V_w\exp\left[-\frac{|\mathbf r-\mathbf R_{j,\alpha}|^2}{2\sigma^2}\right]\right\},
\end{equation}
where \(\mathbf 1_{\Omega_{w,L}}\) equals one inside the region $\Omega_{w,L}$ and zero outside. The width $w$ and length $L$ have to be chosen such that tunneling from inside the junction outside is negligible. 

The tunneling couplings between different wells are controlled by the site separations, well depth, and Gaussian width. To obtain well-defined and appreciable tunneling, the parameters must provide sufficient overlap between neighboring localized states while retaining distinct wells separated by barriers.

\subsection{Continuous \texorpdfstring{$Y$}{Y}-junction}
\label{sec:continuous}

\begin{figure}
    \centering
    \includegraphics[width=0.6\linewidth]{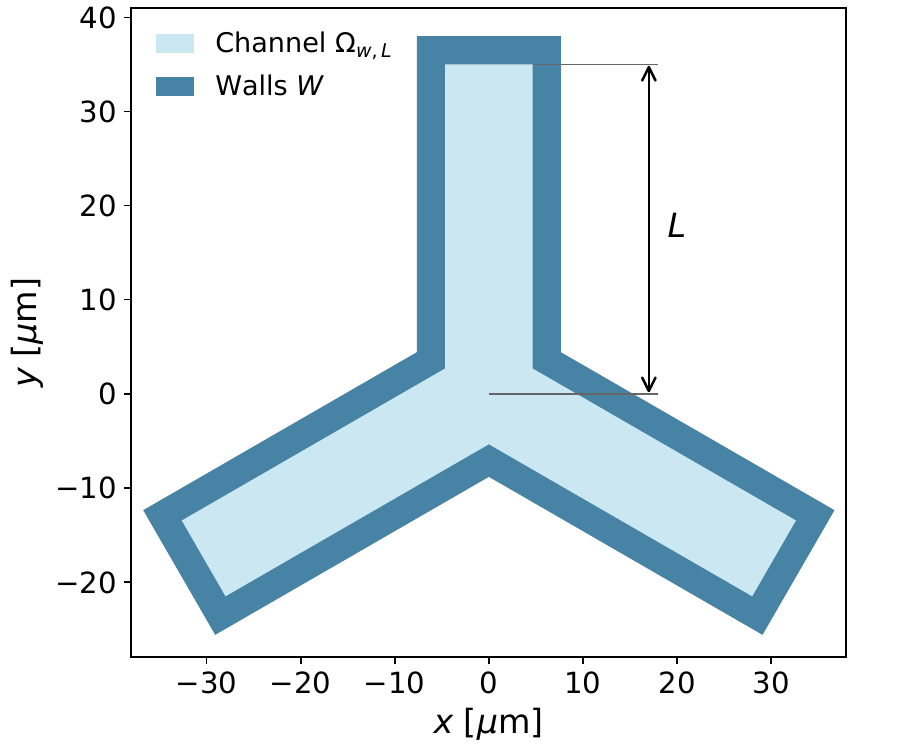}
    \caption{Geometry of the continuous Y-junction.
    The three channels $\Omega_{w,L}$ (light blue) have width
    $w=9.3\,\mu\mathrm{m}$ and extend a distance $L=35\,\mu\mathrm{m}$
    from the origin to the inner face of each end wall.
    The side and end walls $W$ (dark blue) have thickness
    $s=3\,\mu\mathrm{m}$.}
\label{fig:continuous_scheme}
\end{figure}

\begin{figure}
    \centering
    \includegraphics[width=\linewidth]{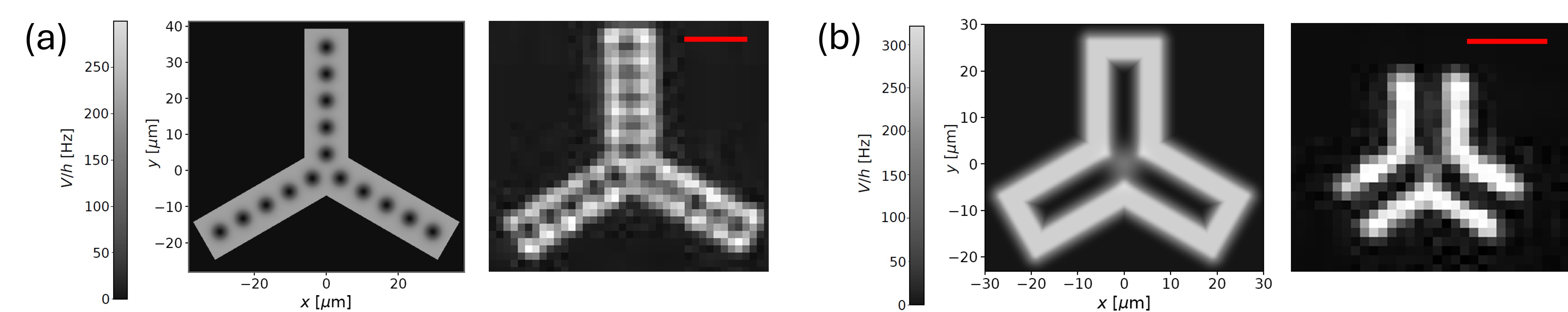}
    \caption{Planar trapping potentials and measured optical intensity profiles for (a) discrete and (b) continuous $Y$-junctions. In each panel, the left image shows the calculated potential $V/h$ for blue-detuned trapping at $532\,\mathrm{nm}$, and the right image shows the corresponding light profile recorded at $1064\,\mathrm{nm}$, hence with a length scale larger by a factor of two. The scale bar in the experimental images is $40\,\mathrm{\mu m}$. (a) At $532\,\mathrm{nm}$, the discrete model has a central equilateral triangle of side length $d=8.3\,\mu\mathrm{m}$ and five Gaussian wells along each leg. The intrachain spacing is $d_{\mathrm{bulk}}=7.9\,\mu\mathrm{m}$, the well depth is $V_w/h=300\,\mathrm{Hz}$, and the Gaussian width is $\sigma=1.7\,\mu\mathrm{m}$. The illuminated strips have width $w=13\,\mu\mathrm{m}$ and length $L=42\,\mu\mathrm{m}$. (b) At $532\,\mathrm{nm}$, the continuous model has channel width $w=9.3\,\mu\mathrm{m}$, arm length $L=25\,\mu\mathrm{m}$, and wall thickness $s=3\,\mu\mathrm{m}$. The repulsive walls have height $V_0/h=300\,\mathrm{Hz}$ and Gaussian decay length $\sigma_W=1.5\,\mu\mathrm{m}$. The central Gaussian barrier has height $V_c/h=150\,\mathrm{Hz}$ and width $\sigma_c=2.7\,\mu\mathrm{m}$.}
\label{fig:junctions}
\end{figure}

The second geometry consists of three continuous waveguides joined through a central region (see Fig.~\ref{fig:junctions}(b)). We refer to this geometry as the continuous $Y$-junction. Each waveguide has nominal width $w$ and extends a distance $L$ from the origin to the inner face of its end wall. Walls of thickness $s$ surround the channels and close their outer ends. Using the angles $\theta_\alpha$ defined in Eq.~\eqref{eq:basisvec}, we introduce the transverse unit vectors
\begin{equation}
\mathbf n_\alpha=(-\sin\theta_\alpha,\cos\theta_\alpha).
\end{equation}
As illustrated in Fig.~\ref{fig:continuous_scheme}, we construct the
Y-shaped region $\Omega_{a,\ell}$ by joining three rectangular strips of
width $a$ and length $\ell$ at the origin, with their axes separated by
$120^\circ$. In terms of the longitudinal and transverse coordinates along
each arm, this gives
\begin{equation}
\Omega_{a,\ell}
=
\bigcup_{\alpha=1}^{3}
\left\{
\mathbf r\in\mathbb R^2:
0\leq\mathbf r\cdot\mathbf e_\alpha\leq\ell,
\quad
|\mathbf r\cdot\mathbf n_\alpha|\leq\frac{a}{2}
\right\}.
\label{eq:Omega}
\end{equation}
The channels occupy $\Omega_{w,L}$. To construct the walls, we widen each
arm by $s$ on either side and extend it by $s$ at its outer end. The
region added in this way is
\begin{equation}
W=\Omega_{w+2s,L+s}\setminus\Omega_{w,L}.
\end{equation}
The wall contribution to the potential depends on how far a point
$\mathbf r$ lies from the nearest wall. This distance is zero throughout
$W$ and is given by
\begin{equation}
\rho_W(\mathbf r)=\inf_{\mathbf q\in W}|\mathbf r-\mathbf q|.
\end{equation}
The potential is then
\begin{equation}
V_2(\mathbf r)
=
V_0\exp\left[
-\frac{\rho_W(\mathbf r)^2}{2\sigma_W^2}
\right]
+
V_c\exp\left[
-\frac{|\mathbf r|^2}{2\sigma_c^2}
\right],
\label{eq:V2}
\end{equation}
where $V_0>0$ sets the wall height and $\sigma_W$ controls the decay of the wall potential into the surrounding regions. The wall contribution equals $V_0$ within $W$ and has Gaussian tails extending into the channels and the exterior. Consequently, $w$ denotes the geometric channel width. The width accessible to the atoms depends on their energy and the wall parameters.

The second term represents a repulsive Gaussian centered at the junction, with amplitude $V_c>0$ and width $\sigma_c$. Together with the channel geometry and wall profile, these parameters control the coupling between waveguides. For a weakly interacting condensate, the relevant energy scale is the chemical potential, which must be compared with combined potential in the central region. It is also necessary the ensure that tunneling outside of the barriers is negligible.

\section{Estimates for the tunneling couplings}\label{sec:3}

In this section, we determine the tunneling coupling for the two potentials introduced in the previous section by constructing two- and three-mode approximations to the Gross--Pitaevskii equation (GPE). The same approach applies to coupled potential wells and coupled waveguides. The difference lies in the spatial regions represented between which tunneling takes place: individual sites for the discrete junction and entire legs for the continuous junction.

Assuming a potential of the form \eqref{eq:Vtot} and that excitations in the $z$-direction are negligible, we factorize the condensate wavefunction as $\Psi_{3\mathrm{D}}(\mathbf{r},z,t)=\Psi_{2\mathrm{D}}(\mathbf{r},t)\chi(z)$, where $\chi(z)$ is normalized to unity. The dynamics of a weakly interacting BEC can be described by the GPE in two dimensions:
\begin{equation}
i\hbar\partial_t\Psi_\mathrm{2D}=
\left[-\frac{\hbar^2}{2m}\nabla^2+V(\mathbf{r})+g_{\mathrm{2D}}|\Psi_\mathrm{2D}|^2\right]\Psi_\mathrm{2D},
\qquad
g_{\mathrm{2D}}=a_s\sqrt{\frac{8\pi\hbar^3\omega_z}{m}},\label{eq:gpe2D}
\end{equation}
with $a_s$ the s-wave scattering length and $\omega_z$ the confinement frequency in $z$ direction. Here $\int dx\,dy\,|\Psi_{\mathrm{2D}}|^2=N$, where $N$ is the total particle number, and the transverse zero-point energy has been absorbed into the overall phase. Following the approach described e.g. in \cite{raghavan1999coherent,saha2021dynamical} we look for approximate solutions in terms of localized, time-independent modes:
\begin{equation}
\Psi_{\mathrm{2D}}(\mathbf r,t)\simeq\sum_{i=1}^{\mathcal N}\psi_i(t)\phi_i(\mathbf r),\qquad\int\phi_i^*\phi_j\,d^2r=\delta_{ij}.\label{eq:modeansatz}
\end{equation}
where $\mathcal{N}=3N_s$ and $\mathcal{N}=3$ for the discrete and the continuous $Y$-junction respectively. The occupation of each mode is given by $N_i=|\psi_i|^2$.

\subsection{Discrete \texorpdfstring{$Y$}{Y}-junction}
For the discrete geometry, each mode is localized in one Gaussian well. We will consider the case where each Gaussian is well separated and interactions between different sites can be neglected. Then one can insert \eqref{eq:modeansatz} into \eqref{eq:gpe2D} to obtain the discrete nonlinear Schr\"odinger equation \cite{trombettoni2001discrete}:
\begin{equation}
i\hbar\dot\psi_i=\epsilon_i\psi_i-\sum_{j\ne i}K_{ij}\psi_j+U_i|\psi_i|^2\psi_i,
\end{equation}
where
\begin{equation}
\label{parameters}
\epsilon_i=\int\phi_i^*\left(-\frac{\hbar^2}{2m}\nabla^2+V_1(\mathbf{r})\right)\phi_i\,d^2r,
\qquad
K_{ij}=-\int\phi_i^*\left(-\frac{\hbar^2}{2m}\nabla^2+V_1(\mathbf{r})\right)\phi_j\,d^2r,
\qquad
U_i=g_{\mathrm{2D}}\int|\phi_i|^4d^2r.
\end{equation}
An example of the variational calculation of the parameters in \eqref{parameters} for regular 2D and 3D lattices is in \cite{trombettoni2005observable}. 
In $K_{ij}$ only tunneling between nearest neighbor sites is retained. As a further simplification, in our $Y$-junction setup, we consider just two distinct tunneling rates: $K_{\mathrm{chain}}$ between site $i$ and site $i+1$ of the same chain, and $K_{\mathrm{Y}}$ between sites $i=0$ of different chains. For the numerical calculation of $K_{\mathrm{chain}}$ and $K_{\mathrm{Y}}$ we use modified potentials with just the contributions of the participating wells:
\begin{align}
    V_{1,\mathrm{chain}}(\mathbf r)&=-V_w\left[\exp\left(-\frac{|\mathbf r-\mathbf R_{0,\alpha}|^2}{2\sigma^2}\right)+\exp\left(-\frac{|\mathbf r-\mathbf R_{1,\alpha}|^2}{2\sigma^2}\right)\right],\\
    V_{1,\mathrm{Y}}(\mathbf r)&=-V_w\sum_{\alpha=1}^3\exp\left(-\frac{|\mathbf r-\mathbf R_{0,\alpha}|^2}{2\sigma^2}\right).
\end{align}
Here we assumed that the width of illuminated $Y$-shaped region is large enough to not play a role for tunneling. The mode functions $\phi_{i,\alpha}$ are determined by minimizing the mean field energy with $N$ particles in that mode under different constraints:
\begin{equation}
    E[\phi]=\int\phi^*\left(-\frac{\hbar^2}{2m}\nabla^2+V_1(\mathbf{r})+\frac{g_{2\mathrm{D}}(N-1)}{2}|\phi|^2\right)\phi\,d^2r.
\end{equation}
For the two-site problem, we impose even and odd parity under reflection exchanging the wells. The resulting normalized orbitals $\phi_s$ and $\phi_a$ have equal populations in the two wells and give localized modes $\phi_{1,2}=(\phi_s\pm \phi_a)/\sqrt{2}$. For the equilateral triangle, we use the fully symmetric ground state $\phi_s$ and a chiral state $\phi_+$ whose wavefunction acquires a phase $e^{i2\pi/3}$ under a threefold rotation and its time-reverse $\phi_-=\phi_+^*$. These symmetry sectors ensure equal populations in the three wells, allowing the states to be compared at the same mean occupation. The localized orbitals are 
\begin{equation}
    \phi_j=(\phi_s+e^{-i\theta_j}\phi_++e^{i\theta_j}\phi_-)/\sqrt{3},\quad \mathrm{with},\ \theta_j=2\pi(j-1)/3. \label{eq:threesiteansatz}
\end{equation}
The resulting orthonormal localized modes are then used to evaluate the tunneling rates $K_{\mathrm{chain}}$ and $K_{\mathrm{Y}}$. We also introduce the Josephson energy scale of the junction \cite{barone1982physics,morsch2006dynamics}, as
\begin{equation}
E_{J,\mathrm chain}=2\bar N K_{\mathrm chain},\quad E_{J,\mathrm Y}=3\bar N K_{\mathrm Y},
\end{equation}
where $\bar N$ is the mean occupation of each of the wells. 

\subsection{Continuous \texorpdfstring{$Y$}{Y}-junction}
For the continuous junction we retain $\mathcal{N}=3$ modes, which are, however, extended throughout one guide. For long waveguides, interactions substantially modify the density distribution and tunneling \cite{meier2001josephson}. We therefore include interactions both in the calculation of the orbitals and through the leading density-induced correction to the tunneling coupling. We observe that the standard calculation used for double well potentials, in which the two wells have a finite size (which is not too large with respect to the width of the barrier), involves the energy difference of the ground and the excited states, which in turn gives the frequency of Josephson oscillations \cite{smerzi1997quantum}. This has to be compared with the case of long waveguides with a weak link among them, where this energy difference is going to be vanishing, due to the large size of the two systems. Therefore, we proceed as in the following. Since the potential \eqref{eq:V2} is symmetric under $2\pi/3$ rotation and reflections one can write the localized guide modes using ansatz \eqref{eq:threesiteansatz}. We assume that internal density and phase excitations are negligible and retain interaction terms with three factors of one mode and one of another. Retaining the dependence of the localized wavefunctions $\phi_i$ \cite{smerzi2003nonlinear}, the resulting dynamical equations are found to be:
\begin{equation}
i\hbar\dot\psi_i=
\left[\epsilon+UN_i+D\sum_{j\ne i}
\left(\psi_i^*\psi_j+\psi_j^*\psi_i\right)\right]\psi_i
-\sum_{j\ne i}\left[K_0-D(N_i+N_j)\right]\psi_j,
\end{equation}
where $i,j=1,2,3$ and $H_0=-\frac{\hbar^2}{2m}\nabla^2+V_2(\mathbf{r})$, with 
\begin{align}
\epsilon&=\int\phi_i H_0\phi_i,d^2r,\quad
K_0=-\int\phi_i H_0\phi_j,d^2r,\\
U&=g_{\mathrm{2D}}\int\phi_i^4\,d^2r,\quad
D=g_{\mathrm{2D}}\int\phi_i^3\phi_j,d^2r.
\end{align}
The coefficients are independent of the guide indices by symmetry.
The leading order tunneling coefficient thus depends on the occupations $N_i$. To extract a single tunneling coefficient we evaluate this expression at a balanced occupation $N_i=N/3=\bar{N}$, which allows to define
\begin{equation}
\label{K_D}
    K=K_0-2D\bar N.
\end{equation}
Notice that, while in double well configurations such as \cite{albiez2005direct} the parameter $D$ proportional to $\int \phi_i^3 \phi_j$ is usually negligible can be included in $K$, for the long waveguides case considered here we prefer to write it in the form \eqref{K_D} since it turns out to be quantitatively not negligible.

The effective tunneling coupling $K$ can be calculated from the mean field energies of the symmetric state $E_s$ and either chiral state $E_{\pm}$:
\begin{equation}
    K=\frac{E_{\pm}-E_s}{3},
\end{equation}
where
\begin{equation}
    E_{s/\pm}=\int\phi^*_{s/\pm}\left(-\frac{\hbar^2}{2m}\nabla^2+V_1(\mathbf{r})+\frac{g_{2\mathrm{D}}(N-1)}{2}|\phi_{s/\pm}|^2\right)\phi_{s/\pm}\,d^2r.
\end{equation}
For the continuous junction, the corresponding Josephson energy scale is
\begin{equation}
E_J=3\bar N K,
\end{equation}
where each mode now represents an entire guide. As we are interested in junction properties, we want to consider the case of long waveguides $L$ where their effect on junction dynamics tends to diminish. At fixed bulk density, increasing the guide length $L$ reduces the normalized mode amplitudes near the junction as $L^{-1/2}$, giving $K\propto L^{-1}$, while $N\propto L$. Thus $E_J$ remains finite due to the fact that the junction can still support a finite particle transfer rate, although the fraction of the total population transferred per unit time becomes small. The convergence of $E_J$ to a finite value as $L$ increases \cite{meier2001josephson} 
has been verified numerically. This is discussed in the following subsection, alongside a comparison of the tunneling couplings for both geometries.

\subsection{Numerical and experimental results}
We assume for both geometries a BEC of $^{87}$Rb atoms with $a_s=100\,a_0$ and transverse trapping frequency $\omega_z/(2\pi)=100\,\mathrm{Hz}$. Starting from the experimental profiles in Fig. \ref{fig:junctions}, which are obtained with red-detuned $1064\,\mathrm{nm}$ light, we determine the length scales in both geometries: namely, as discussed at the beginning of Section \ref{sec:2}, we divide the experimental length scales by a factor of two to account for a change to blue-detuned $532\,\mathrm{nm}$ light. The halved parameters are therefore $d=7.9\,\mu\mathrm{m}$, $d_{\mathrm{bulk}}=8.3\,\mu\mathrm{m}$ and $\sigma=1.6\,\mu\mathrm{m}$ in the discrete junction and $\sigma_c=2.9\,\mu\mathrm{m}$, $w=9.3\,\mu\mathrm{m}$, $\sigma_W=1.9\,\mu\mathrm{m}$ in the continuous one. 

\begin{figure}
    \centering
    \includegraphics[width=\linewidth]{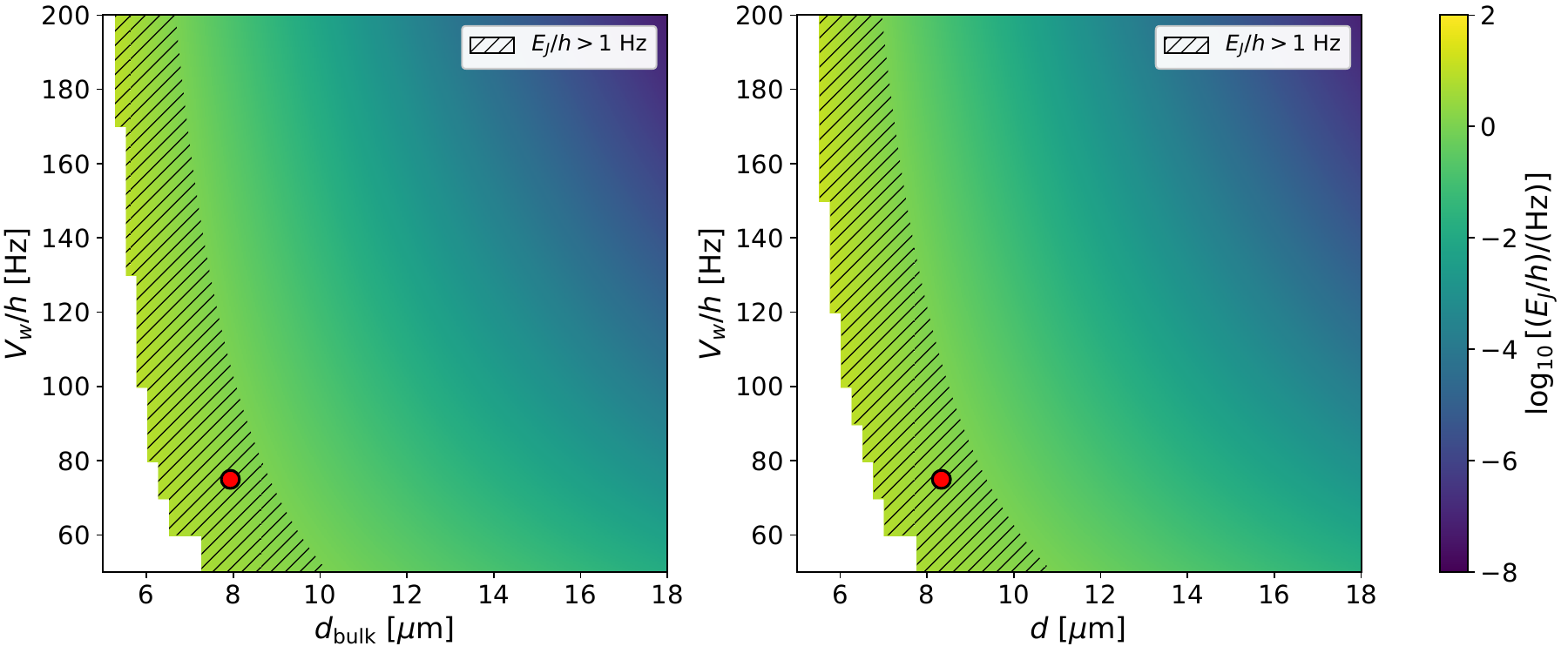}
    \caption{Josephson energy $E_J$ in the discrete $Y$-junction for two sites in the bulk (left) and the three sites of the central triangle (right) as a function of the well depth $V_w/h$ and the bulk lattice spacing $d_{\mathrm{bulk}}$  or junction spacing $d$ at a transverse trapping frequency of $\omega_z/2\pi=100\,\mathrm{Hz}$ and fixed Gaussian width $\sigma=1.6\,\mu\mathrm{m}$. The color scale represents $\log_{10}[(E_J/h)/\mathrm{Hz}]$, while the hatched regions indicate $E_J/h>1\,\mathrm{Hz}$. The red markers indicate the parameter values $d_{\mathrm{bulk}}=7.9\,\mu\mathrm{m}$ and $d=8.3\,\mu\mathrm{m}$, respectively, both at $V_w/h=75\,\mathrm{Hz}$.}
    \label{fig:EJ_discrete}
\end{figure}

Figure \ref{fig:EJ_discrete} shows the Josephson energy scales $E_J/h$ for the two-well and triangular configurations as functions of the corresponding separation $d$ or $d_{\mathrm{bulk}}$ and well depth $V_w$, at fixed Gaussian width $\sigma=1.6\,\mu\mathrm{m}$ and mean occupation $\bar N=2$ per well. The effects of higher occupation are discussed in Appendix \ref{app:2}. Increasing the separation suppresses tunneling, as the overlap between localized orbitals decreases. The plots identify the parameter range supporting appreciable coupling within the adopted localized-mode description. For visual guidance, the hatched region marks $E_J/h>1\,\mathrm{Hz}$. This reference scale is chosen to highlight tunneling rates which are in principle measurable for experiments permitting coherent evolution of several seconds, and does not represent a universal criterion for experimentally observable tunneling. Points at small separations and barrier heights are omitted if the chemical potentials lies above the interwell barrier or if the tunneling states are not sufficiently well separated to the remaining spectrum (this is shown as a white region in Fig.~\ref{fig:EJ_discrete}). The Josephson energy at the experimental parameters 
is indicated by a red marker with the values $E_J/h\approx2.0\,\mathrm{Hz}$ for the two-well configuration and $E_J/h\approx2.2\,\mathrm{Hz}$ for the three-well one, which therefore both lie inside the hatched region.
Since the red-marked point is inside the hatched region, it corresponds to a physical situation in which the two-mode model works and at the same time the tunneling is large enough to be experimentally observable. This shows that using an SLM as done in this paper one can have realistic and observable tunneling between the legs.

\begin{figure}
    \centering
    \includegraphics[width=\linewidth]{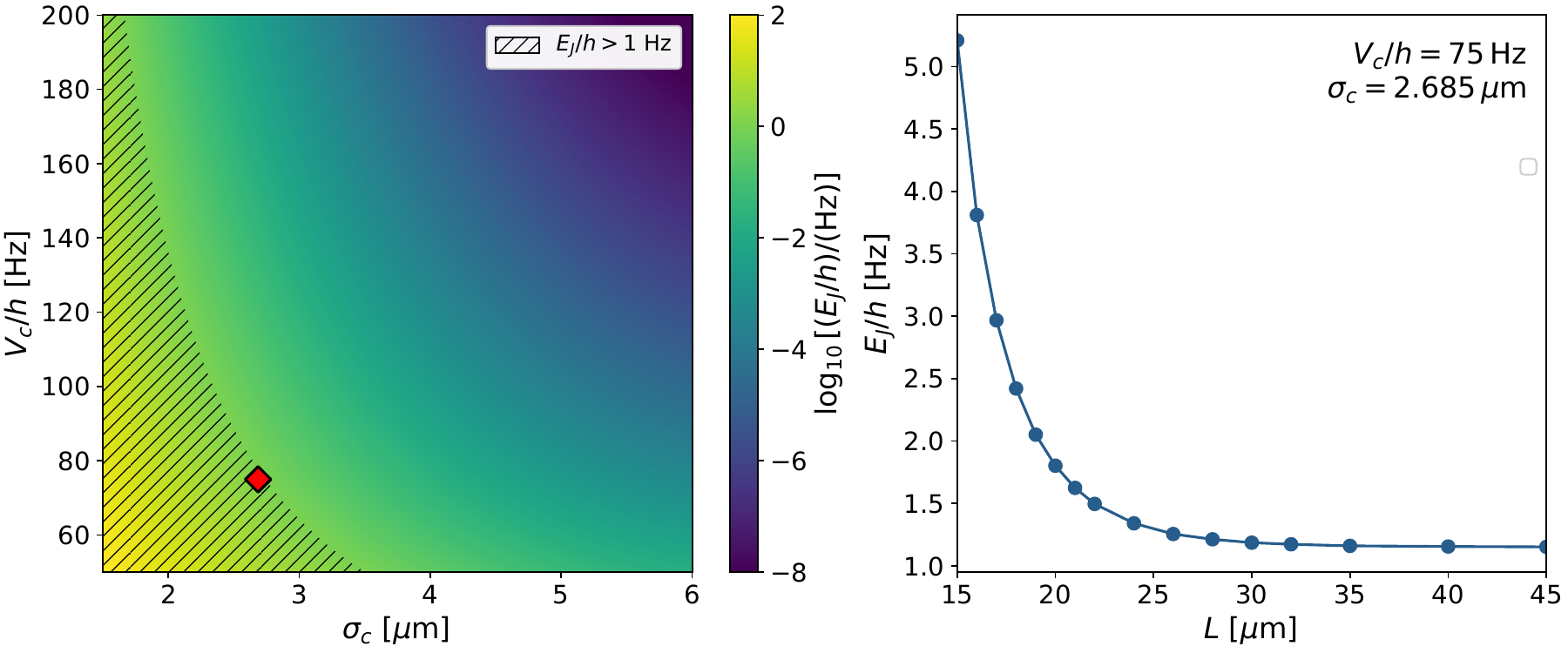}
    \caption{Josephson energy $E_J$ in the continuous $Y$-junction as a function of the central Gaussian height $V_c/h$ and width $\sigma_c$ at $L=30\,\mu\mathrm{m}$ (left). The color scale represents $\log_{10}[(E_J/h)/\mathrm{Hz}]$, while the hatched regions indicate $E_J/h>1\,\mathrm{Hz}$. The red marker identifies the parameter values $V_c=75\,\mathrm{Hz}$ and $\sigma_c=2.9\,\mathrm{\mu m}$. At each point, $N$ is adjusted to maintain a mean planar density of $1.81\,\mathrm{atoms/}\mu\mathrm{m}^{-2}$ in an interior sampling window. We also plot the Josephson energy as a function of $L$ at $V_c/h=75\,\mathrm{Hz}$, $\sigma_c=2.7\,\mu\mathrm{m}$ and the same fixed planar density (right). Both panels use $w=9.3\,\mu\mathrm{m}$, $\sigma_W=1.9\,\mu\mathrm{m}$, $V_0=(255/127)V_c$, and $\omega_z/(2\pi)=100\,\mathrm{Hz}$.}
    \label{fig:EJ_continuous}
\end{figure}

For the continuous $Y$-junction, Fig. \ref{fig:EJ_continuous} shows the Josephson energy as a function of the amplitude $V_c$ and width $\sigma_c$ of the central Gaussian barrier, for a fixed guide length $L=30\,\mu\mathrm{m}$. The parameters characterizing the waveguides are chosen to be $w=9.3\,\mu\mathrm{m}$, $\sigma_W=1.9\,\mu\mathrm{m}$ and $V_0=(255/127)V_c$ to allow comparison with the experimental light intensity profile. At each point, the total particle number is adjusted to maintain a fixed density of $1.81 \,\mathrm{atoms}/\mu \mathrm{m}^2$ far from the junction and the end walls. In this way, changes in the tunneling coupling can be attributed to the central barrier rather than to variations in the density of the condensate.

The Josephson energy decreases strongly with increasing barrier width and height. Only configurations for which the chemical potential lies below the inter-guide saddle and the weakly coupled modes remain well defined are shown. Just as in the discrete case, we have added a hatched region to indicate $E_J/h>1\,\mathrm{Hz}$. As before, we indicate the halved experimental parameters by a red marker, at which point the Josephson energy has the value $E_J/h\approx1.2\,\mathrm{Hz}$. Also here, the red-marked is inside the hatched region.

It is important to note that $E_J$ sets the characteristic energy scale for particle transfer across the junction which depends on the length of the junction for finite values of $L$, however, it is expected that this dependence diminishes with larger $L$.  To show this, we examine in Figure \ref{fig:EJ_continuous} the dependence of $E_J$ on the guide length $L$ at fixed bulk density, with the remaining parameters chosen to agree with the experimental values. One can observe that changes to $E_J$ for lengths larger than $L=30\,\mu\mathrm{m}$ are negligible for the central Gaussian with the chosen parameters. Larger widths $\sigma_c$ might lead to significant dependence on $L$ even for longer guides. 

\section{Conclusions and outlook}

In this work, we have investigated the tunneling properties of ultracold bosons in two different realizations of a $Y$-junction: a discrete geometry consisting of three chains of potential wells connected through a central region, and a continuous geometry consisting of three waveguides coupled through a tunable potential barrier. We have determined the tunneling coefficients and the corresponding Josephson energy scales for both geometries, identifying the range of parameters for which tunneling is expected to be experimentally accessible (and at the same, the two-mode model and the tunneling Hamiltonian valid).

Our results highlight the crucial role played by the details of the merging of the three legs in the central region. In the discrete geometry, the independent control over the distance between the sites forming the central triangle and the spacing between neighboring sites along the chains allows one to tune the tunneling at the junction with respect to that in the bulk. In the continuous geometry, the coupling between the waveguides can be controlled by varying the height and spatial extension of the central potential barrier. Furthermore, at fixed bulk density and for the parameters considered here, we have shown that the Josephson energy approaches a finite value upon increasing the length of the waveguides, therefore becoming essentially independent of their length. This allows one to characterize the tunneling properties of the junction in terms of an energy scale primarily determined by the central region and the density of the gas.

We experimentally generated the optical intensity profiles corresponding to both geometries using an SLM. Based on the spatial characterization of these profiles, our estimates indicate that Josephson energies of the order of $h\times 1$ Hz or larger can be achieved with realistic trapping parameters. The spatial resolution of the optical setup is particularly important in this respect, given the strong dependence of the tunneling coefficients on the characteristic length scales of the central region. 

Regarding future work based on our findings, we note that a guided interferometer has been proposed by connecting two $Y$-junctions to recombine the propagating matter waves after splitting \cite{andersson2002multimode,dumke2002interferometer,mueller2008guided}. An extension to a chain of these rings, promising enhanced sensitivity, has been proposed as well \cite{search2009sagnac}. Using our results, one can then proceed to estimate the coefficients of the effective Hamiltonian for these configurations and predict the senstivity of these proposed interferometric schemes. 

In this paper we used the holographic SLM route to create the $Y$-junction using using standard off-the-shelf optical components. However we foresee that alternative realizations of the $Y$-junction, in both geometries, can be achieved using 
digital micromirror devices (DMD) \cite{gauthier2021dynamic}. For the discrete scheme, one can also use optical tweezers \cite{kaufman2021quantum}, therefore potentially accessing values for the width of the central region $d$ of order of $1 \mu m$ \cite{kwon2020strongly}. This improvement of the spatial resolution would enlarge the range of accessible tunneling couplings and allow for greater flexibility in the design of the junctions. We also note that our analysis would help address whether the two-mode regime of weak coupling is actually reached for DMD or optical tweezers $Y$-junctions. Finally, an interesting avenue of research is to consider the strongly interacting regimes and to reliably assess the critical temperature for the Kondo physics in the $Y$-junction.

\begin{acknowledgments}
    Discussions with A. Minguzzi, W.J. Chetcuti and L. Pezz\`{e} are very gratefully acknowledged. N.T. and A.T. acknowledge funding from the European Union’s Horizon Europe Research and Innovation Programme under the Marie Sk\l{}odowska-Curie Doctoral Network MAWI (Matter-Wave Interferometers) under the grant agreement No. 101073088.
    R.T. and D.C. acknowledge funding from UKRI grant EP/X030369/1 ”MatterWave Interferometers”.   
\end{acknowledgments}
\appendix

\section{Experimental setup and methods}\label{app:0}

Our setup includes an SLM (Hamamatsu LCOS-SLM X10468), a $f= 75$ mm achromatic doublet lens (Thorlabs AC508-075-B) to focus the light profile on the target plane, and a Thorlabs camera (DCU224M) for image acquisition. We work with 1064 nm light, but given that SLMs are available over a wide range of frequencies, the same profiles can also be realized with $532$ nm light, which is the case considered for the calculation of tunneling rates. The 8-bit phase mask applied on the pixels of the SLM is computed with the conjugate gradient algorithm \cite{harte2014conjugate}. The smallest details of the profiles, namely the dimension and spacing of the gaussian spots in the discrete junction, and the dimension of the central Gaussian in the continuous junction, are close to the diffraction limit of the optical system, which is 10~$\mu$m. The camera has a pixel size of $4.65$ $\mu$m, leading to visible pixelization of the experimental profiles in Fig. \ref{fig:junctions}. The small discrepancies between the target profiles and the experimental profiles visible in Fig. \ref{fig:junctions} are caused by an imperfect SLM response and by imperfections in the optical setup. In future, these discrepancies can be reduced with error-correction algorithms as shown in \cite{gauthier2021dynamic}.

\section{Red-detuned light profiles}\label{app:1}

Red-detuned light provides an alternative way to realize both $Y$-junction geometries. Because in this case atoms are attracted to regions of high intensity, the trapping regions can be written directly into the light pattern. In the discrete geometry, three chains of bright spots define the potential wells along the legs, with no need for an illuminated background. In the continuous geometry, three bright stripes define the waveguides. The spacing between their inner ends can be varied to control the coupling at the junction.

\begin{figure}
    \centering
    \includegraphics[width=0.7\linewidth]{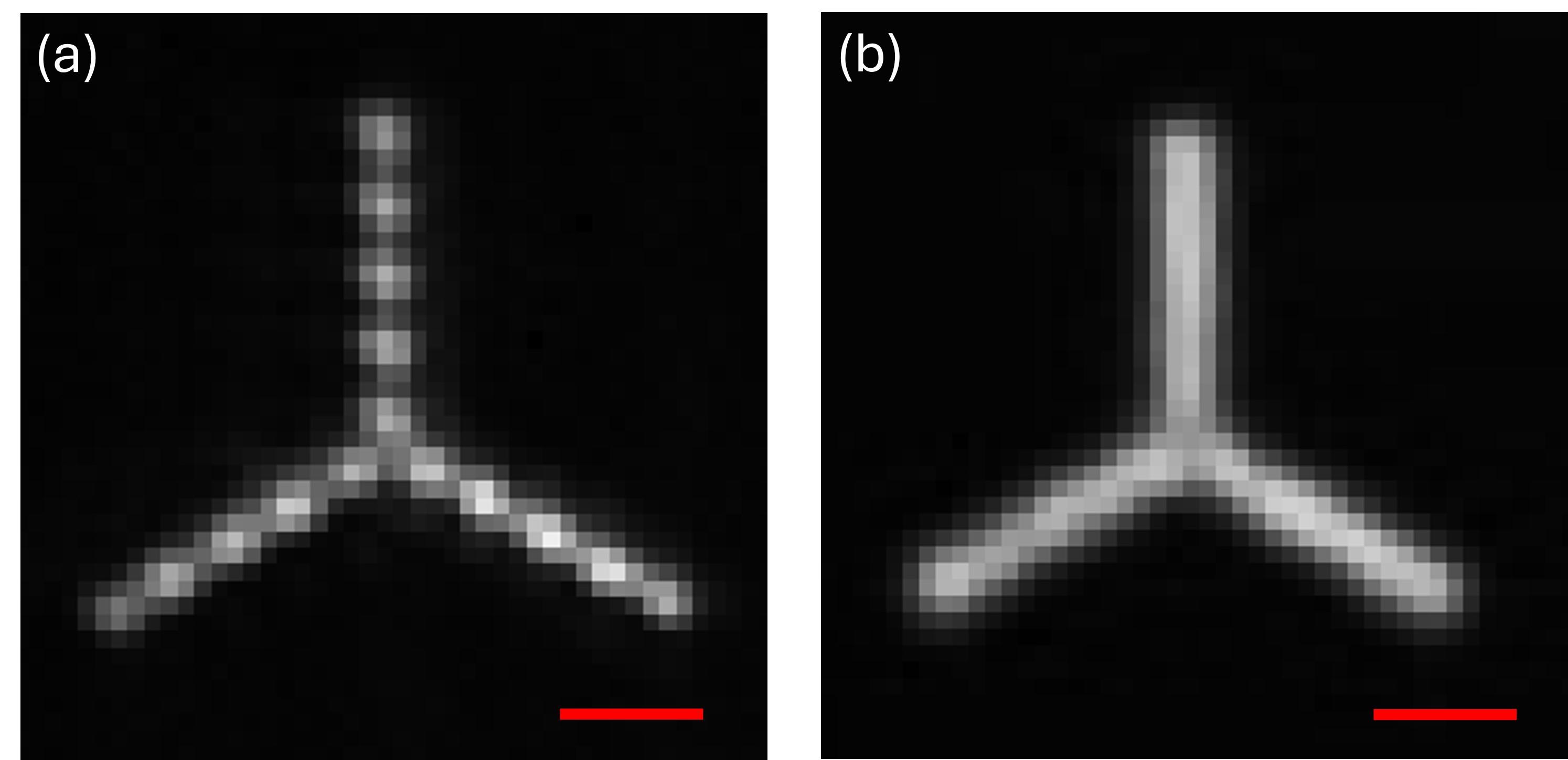}
    \caption{Experimental images of the red-detuned $Y$-junction potentials
    in the (a) discrete and (b) continuous geometries. The scale bar represents $40\,\mu\mathrm{m}$.}
    \label{fig:red_detuned_profiles}
\end{figure}

Figure~\ref{fig:red_detuned_profiles} shows the measured intensity profiles at $1064\,\mathrm{nm}$. These images demonstrate that the optical setup can produce both patterns for attractive confinement. However the characteristic length scales are too large to provide sufficient tunneling. Hence the tunneling estimates in the main text refer to the blue-detuned designs proposed for $532\,\mathrm{nm}$ light.

\section{Occupation dependence of the tunneling rates in the discrete junction}
\label{app:2}

We recalculate the localized orbitals of the central three-well triangle
at the parameter point marked in Fig.~\ref{fig:EJ_discrete}, varying the
mean occupation per well $\bar N=N/3$. We show the resulting tunneling rate $K_{\mathrm Y}$, instead of the Josephson energy to get rid of the trivial dependence on $\bar N$ of the latter. As can be inferred from Table \ref{tab:triangle-occupation}, the interaction induced deformation of the wavefunction has a negligible effect for our parameter values and atom species for $2-20$ atoms per well.
\begin{table}[htbp]
    \centering
    \caption{Tunneling rate $K_{\mathrm Y}/h$ for the central
    triangle at $V_w/h=75\,\mathrm{Hz}$ and $d=8.3\,\mu\mathrm{m}$.
    The Gaussian width and axial trapping frequency are the same as in
    Fig.~\ref{fig:EJ_discrete}.}
    \label{tab:triangle-occupation}
    \begin{tabular}{cc}
        \hline
        \noalign{\vskip 2pt}
        $\bar N$  & $K_{\mathrm Y}/h$ (Hz) \\
        \hline
        2  & 0.3709 \\
        3  & 0.3709 \\
        5  & 0.3709 \\
        10 & 0.3709 \\
        20 & 0.3710 \\
        \hline
    \end{tabular}
\end{table}

\bibliography{bibliography}

\end{document}